\documentclass[twocolumn,showpacs,superscriptaddress,preprintnumbers,amsmath,amssymb,prc,floatfix,longbibliography]{revtex4-1}

\usepackage{graphicx}
\usepackage{dcolumn}
\usepackage{bm}
\usepackage{amsfonts}
\usepackage{amssymb}
\usepackage{multirow}
\usepackage{xcolor}
\usepackage{etoolbox}
\usepackage{CJKutf8}
\usepackage[colorlinks=true,allcolors=blue]{hyperref}
\renewcommand{\doibase}{https://doi.org/\romannumeral-`0}
\makeatletter
\patchcmd{\@bibdataout@aps}
  {author="00",editor="1",pages="1",title="0",year="0"}
  {author="08",editor="1",pages="0",title="0",year="1"}
  {}{\ClassError{rFW_deformed}{Could not configure the bibliography}{Check the REVTeX 4.1 bibliography controls.}}
\makeatother
\graphicspath{{figures/}}

\begin{document}

\title{Non-relativistic expansion of the Dirac equation with axially deformed scalar and vector potentials by the reconstituted Foldy-Wouthuysen transformation}

\author{Yixin Guo (\begin{CJK*}{UTF8}{gbsn}郭一昕\end{CJK*})}
\email{yixin.guo@riken.jp}
\affiliation{RIKEN Nishina Center for Accelerator-Based Science, Wako 351-0198, Japan}

\author{Haozhao Liang (\begin{CJK*}{UTF8}{gbsn}梁豪兆\end{CJK*})}
\email{haozhao.liang@phys.s.u-tokyo.ac.jp}
\affiliation{Department of Physics, Graduate School of Science, The University of Tokyo, Tokyo 113-0033, Japan}
\affiliation{Quark Nuclear Science Institute, The University of Tokyo, Tokyo 113-0033, Japan}
\affiliation{RIKEN Center for Interdisciplinary Theoretical and Mathematical Sciences (iTHEMS), Wako 351-0198, Japan}

\date{\today}

\begin{abstract}
The reconstituted Foldy-Wouthuysen transformation is extended to axially deformed systems by expanding the Dirac Hamiltonian in powers of $1/M^\ast$, where $M^\ast=M+S$ is the Dirac mass.
The Hermitian Hamiltonian and the relativistic corrections to the vector- and scalar-density operators are derived through the $1/{M^\ast}^3$ order.
A term proportional to $i\boldsymbol{\Sigma}\cdot(\boldsymbol{\nabla} V\times\boldsymbol{\nabla} S)$, which vanishes for spherical potentials, must be retained to preserve Hermiticity for deformed potentials.
For axially deformed Woods-Saxon potentials with $-0.3\le\beta_2\le0.5$, the single-particle energies at the $1/{M^\ast}^3$ order have root-mean-square deviations of $0.15$--$0.18$~MeV from the exact Dirac solutions, with no systematic increase with deformation.
The expansion converges faster than the conventional similarity renormalization group expansion in $1/M$.
The energy splittings of four selected pseudospin doublets agree with the exact values within $0.24$~MeV.
The transformed density operators substantially reduce the neutron-density discrepancies, especially for the scalar density.
Tests with frozen self-consistent NL3 potentials for $^{154}$Sm give similar density improvements and single-particle-energy deviations of about $0.20$~MeV for neutrons and $0.19$~MeV for protons.
\end{abstract}

\maketitle

\section{Introduction}\label{sec:I}

Since the 1970s, density functional theory (DFT) has played a crucial role in investigating the ground-state and excited-state properties of atomic nuclei in a microscopic way \cite{Serot1986, Reinhard1989Rep.Prog.Phys.52.439--514, Ring1996Prog.Part.Nucl.Phys.37.193--263, Bender2003Rev.Mod.Phys.75.121--180, Vretenar2005Phys.Rep.409.101--259, Meng2006Prog.Part.Nucl.Phys.57.470--563, Liang2015Phys.Rep.570.1--84, Meng2015J.Phys.GNucl.Part.Phys.42.093101, Nakatsukasa2016Rev.Mod.Phys.88.045004, Meng2016}.
Both the non-relativistic and the relativistic (covariant) DFTs describe nuclear properties successfully, while the quantitative connection between them is still an open question \cite{Reinhard1989Rep.Prog.Phys.52.439--514, Bender2003Rev.Mod.Phys.75.121--180, Meng2016}.

The non-relativistic expansion of the Dirac equation is considered to be a potential bridge between the relativistic and non-relativistic frameworks.
In 2012, the similarity renormalization group (SRG) method \cite{Wegner1994Ann.Phys.Berl.506.77--91, Bylev1998Phys.Lett.B428.329--333} was first applied to transform the Dirac Hamiltonian into a diagonal form in powers of $1/M$ \cite{Guo2012Phys.Rev.C85.021302}, which has been used to investigate the origin of the pseudospin symmetry (PSS) \cite{Arima1969Phys.Lett.B30.517--522, Hecht1969Nucl.Phys.A137.129--143, Ginocchio1997Phys.Rev.Lett.78.436--439, Meng1998Phys.Rev.C58.R628--R631, Meng1999Phys.Rev.C59.154--163, Ginocchio2005Phys.Rep.414.165--261, Liang2015Phys.Rep.570.1--84} and its breaking \cite{Li2013Phys.Rev.C87.044311, Shi2014Phys.Rev.C90.034318, Xu2015Eur.Phys.J.A51.81, Chen2016Sci.China-Phys.Mech.Astron.59.682011, Sun2017Int.J.Mod.Phys.E26.1750025}.
As a further step, SRG was applied to a general Dirac Hamiltonian with deformed potentials in Ref.~\cite{Guo2014Phys.Rev.Lett.112.062502}, where the contributions of the dynamical term, the spin-orbit term, the relativistic modification of kinetic energy, and the Darwin term to the pseudospin splittings were analyzed as functions of quadrupole deformation \cite{Li2015Phys.Rev.C91.024311}.

However, since the scalar potential, $S\sim-350$~MeV, in the Dirac equation is not small compared with the nucleon mass $M$, the expansion in powers of $1/M$ converges slowly, and the terms up to the $1/M^4$ order are needed to achieve convergence \cite{Guo2019Phys.Rev.C99.054324}.
By using the technique of resummation, which is widely used in studies such as the Brueckner theory \cite{Brueckner1954Phys.Rev.95.217--228, Day1967Rev.Mod.Phys.39.719--744, Shen2019Prog.Part.Nucl.Phys.109.103713}, we have developed the reconstituted SRG method, in which the expansion is performed in powers of $1/M^\ast$ with the Dirac mass $M^\ast=M+S$ \cite{Guo2019Phys.Rev.C99.054324}.
In parallel, the SRG flow equations in powers of $1/M^\ast$ were also studied \cite{Ren2019Phys.Rev.C100.044322}.

Alternatively, the Foldy-Wouthuysen (FW) transformation \cite{Pryce1948Proc.RoyalSoc.A195.62--81, Foldy1950Phys.Rev.78.29--36, Tani1951, Foldy1952Phys.Rev.87.688--693, Greiner1990.277--290} presents a systematic way to derive the non-relativistic expansion, and the resulting Hamiltonian is unitarily equivalent to that obtained with the conventional SRG method when both expansions are treated consistently \cite{Guo2019Chin.Phys.C43.114105}.
Inspired by the reconstituted SRG method, we then proposed the reconstituted FW transformation \cite{Guo2020Phys.Rev.C101.024304}.
The reconstituted FW expansion converges rapidly for single-particle energies. Since the unitary transformation is known explicitly, we can also derive the relativistic corrections to the single-particle vector and scalar densities. These corrections account for the so-called picture-change error between the Schr\"odinger and Dirac pictures \cite{Douglas1974Ann.Phys.N.Y.82.89--155, Hess1986Phys.Rev.A33.3742--3748, Seino2010J.Chem.Phys.132.164108, Nakajima2012Chem.Rev.112.385--402}.

So far, however, the reconstituted FW transformation has been applied only to spherical systems.
Most open-shell nuclei are deformed, and the analysis of the PSS in deformed nuclei in Ref.~\cite{Guo2014Phys.Rev.Lett.112.062502} was performed with the conventional expansion in $1/M$.
Moreover, the gradients of the scalar and vector potentials need not be parallel in deformed systems.
Terms that vanish identically for spherical potentials must therefore be retained, with consistent operator ordering to preserve the Hermiticity of the Hamiltonian.
For the densities, the deformation dependence of the relativistic corrections also needs to be examined, for example through the quadrupole moments.
Therefore, it is interesting and important to extend the reconstituted FW transformation to deformed systems.

In this paper, the reconstituted FW transformation will be extended to axially deformed systems.
Starting from the general operators of Ref.~\cite{Guo2020Phys.Rev.C101.024304}, the Hermitian Hamiltonian for deformed potentials will be derived up to the $1/{M^\ast}^3$ order, together with the relativistic corrections to the vector and scalar densities.
The results will be benchmarked against the exact solutions of the Dirac equation with axially deformed potentials, and also compared with the conventional expansion in powers of $1/M$.

This paper is organized as follows.
In Sec.~\ref{sec:II}, the theoretical framework is presented, including the Hamiltonian and single-particle densities for deformed potentials, and the reduction to axial symmetry.
The numerical details are given in Sec.~\ref{sec:III}.
The results for the single-particle energies, PSS, and densities are discussed in Sec.~\ref{sec:IV}, where the self-consistent relativistic mean-field (RMF) potentials are also examined.
Finally, a summary and perspectives will be given in Sec.~\ref{sec:V}.

\section{Theoretical Framework}\label{sec:II}

\subsection{Reconstituted FW transformation}\label{sec:IIA}

The Dirac Hamiltonian with the scalar $S$ and vector $V$ potentials for nucleons reads \cite{Long2004Phys.Rev.C69.034319, Meng2006Prog.Part.Nucl.Phys.57.470--563, Zhao2010Phys.Rev.C82.054319, Liang2015Phys.Rep.570.1--84}
\begin{equation}\label{Hamiltonian}
H=\boldsymbol{\alpha}\cdot\mathbf{p}+\beta(M+S)+V=\beta M^\ast+\tilde{O}+\tilde{\varepsilon},
\end{equation}
with $\tilde{O}=\boldsymbol{\alpha}\cdot\mathbf{p}$, $\tilde{\varepsilon}=V$, and the Dirac mass $M^\ast=M+S$.
The eigenvalue equation is $H\psi=E\psi$, where $E$ includes the rest mass $M$.
We write $E=\varepsilon+M>0$, where the single-particle energy $\varepsilon$ is measured relative to the free-nucleon threshold and is negative for bound states.
In the reconstituted FW transformation \cite{Guo2020Phys.Rev.C101.024304}, the generator of the first unitary transformation $e^{i\tilde{\Lambda}}$ is
\begin{equation}\label{eq:firstgenerator}
\tilde{\Lambda}=-\frac{i\beta}{4}\left(\frac{1}{M^\ast}\tilde{O}+\tilde{O}\frac{1}{M^\ast}\right),
\end{equation}
and the notations $\mathcal{A}\equiv[\tilde{O},M^\ast]$ and $\mathcal{B}\equiv[\tilde{O},1/M^\ast]$ are used.
Since all the operators are kept general there, the derivation does not rely on spherical symmetry until the radial equations are introduced.
For deformed potentials, however, a term that vanishes in the spherical limit must also be retained, as shown below.

The second-order term containing $\tilde{\varepsilon}$ in the Baker-Campbell-Hausdorff (BCH) expansion \cite{Wilcox1967J.Math.Phys.8.962} of $e^{i\tilde{\Lambda}}He^{-i\tilde{\Lambda}}$ reads
\begin{align}\label{eq:BCH2}
-\frac{1}{2}[\tilde{\Lambda},[\tilde{\Lambda},\tilde{\varepsilon}]]
=\,&-\frac{1}{8{M^\ast}^2}[\tilde{O},[\tilde{O},\tilde{\varepsilon}]]-\frac{1}{8M^\ast}\mathcal{B}[\tilde{O},\tilde{\varepsilon}]\nonumber\\
&+\frac{1}{16M^\ast}\big[[\tilde{O},\tilde{\varepsilon}],\mathcal{B}\big].
\end{align}
See Appendix~\ref{app:A} for the detailed derivation and discussion.
With $\mathcal{B}=i\boldsymbol{\alpha}\cdot\boldsymbol{\nabla} S/{M^\ast}^2$ and $[\tilde{O},\tilde{\varepsilon}]=-i\boldsymbol{\alpha}\cdot\boldsymbol{\nabla}V$, the last term in Eq.~\eqref{eq:BCH2}, which was not included in Ref.~\cite{Guo2020Phys.Rev.C101.024304}, turns out to be
\begin{equation}\label{eq:Hmiss}
H_{\rm new}\equiv\frac{1}{16M^\ast}\big[[\tilde{O},\tilde{\varepsilon}],\mathcal{B}\big]
=\frac{i}{8{M^\ast}^3}\boldsymbol{\Sigma}\cdot(\boldsymbol{\nabla}V\times\boldsymbol{\nabla} S),
\end{equation}
where $\boldsymbol{\Sigma}={\rm diag}(\boldsymbol{\sigma},\boldsymbol{\sigma})$.
For real $S$ and $V$, $H_{\rm new}$ is anti-Hermitian, i.e., $H_{\rm new}^\dagger=-H_{\rm new}$, where $\dagger$ denotes Hermitian conjugation.
It cancels the anti-Hermitian part of the remaining expression in Eq.~(\ref{eq:BCH2}), so the complete expression is Hermitian.
Despite the explicit factor $i$, its matrix elements in the axially symmetric basis introduced in Sec.~\ref{sec:IIC} are real and antisymmetric after the angular phases are separated.
This term vanishes identically for spherical potentials $S(r)$ and $V(r)$, since $\boldsymbol{\nabla} V\times\boldsymbol{\nabla} S=0$, and therefore none of the spherical results of Ref.~\cite{Guo2020Phys.Rev.C101.024304} are affected.
In deformed systems, however, it is necessary for the Hermiticity of the Hamiltonian.
Indeed, denoting the first two terms on the right-hand side of Eq.~(\ref{eq:BCH2}) by $\mathcal{R}$, one has
\begin{equation}
\mathcal{R}-\mathcal{R}^\dagger=-\frac{i}{4{M^\ast}^3}\boldsymbol{\Sigma}\cdot(\boldsymbol{\nabla} V\times\boldsymbol{\nabla} S),
\end{equation}
while $H_{\rm new}^\dagger=-H_{\rm new}$, so that only $\mathcal{R}+H_{\rm new}$ is Hermitian.
Thus, $H_{\rm new}$ completes the operator ordering required for Hermiticity.
In terms of $\Sigma=V+S$ and $\Delta=V-S$, Eq.~(\ref{eq:Hmiss}) reads
\begin{equation}\label{eq:HmissSD}
H_{\rm new}=-\frac{i}{16{M^\ast}^3}\boldsymbol{\Sigma}\cdot(\boldsymbol{\nabla}\Sigma\times\boldsymbol{\nabla}\Delta),
\end{equation}
i.e., it reflects the misalignment between the gradients of \(\Sigma\) and \(\Delta\).

Including $H_{\rm new}$ from Eq.~(\ref{eq:Hmiss}) in Eq.~(10) of Ref.~\cite{Guo2020Phys.Rev.C101.024304}, we obtain the upper-left block of the reconstituted FW Hamiltonian through order $1/{M^\ast}^3$ as $\mathcal{H}^{\rm (F)}_{\rm rFW}=M+\mathcal{H}_{\rm rFW,0}+\mathcal{H}_{\rm rFW,1}+\mathcal{H}_{\rm rFW,2}+\mathcal{H}_{\rm rFW,3}$ with
\begin{subequations}\label{eq:H3D}
\begin{align}
\mathcal{H}_{\rm rFW,0}=\,&\Sigma,\label{eq:H0}\\
\mathcal{H}_{\rm rFW,1}=\,&\mathbf{p}\cdot\frac{1}{2M^\ast}\mathbf{p},\label{eq:H1}\\
\mathcal{H}_{\rm rFW,2}=\,&\frac{1}{8}\left\{\frac{1}{{M^\ast}^2},\boldsymbol{\sigma}\cdot(\boldsymbol{\nabla}\Delta\times\mathbf{p})\right\}+\frac{\boldsymbol{\nabla}^2\Sigma}{8{M^\ast}^2},\label{eq:H2}\\
\mathcal{H}_{\rm rFW,3}=\,&-\frac{1}{8}p^2\frac{1}{{M^\ast}^3}p^2+\frac{(\boldsymbol{\nabla}\Sigma)^2-3\boldsymbol{\nabla} S\cdot\boldsymbol{\nabla}\Sigma}{8{M^\ast}^3}.\label{eq:H3}
\end{align}
\end{subequations}
Hereafter, the superscript (F) will be omitted.
It is important to point out that each term in Eqs.~(\ref{eq:H3D}) is Hermitian by itself.
In particular, the spin-orbit term has to be kept in the form of the anticommutator. (In contrast, rewriting it as $\boldsymbol{\sigma}\cdot(\boldsymbol{\nabla}\Delta\times\mathbf{p})/(4{M^\ast}^2)$ would introduce anti-Hermitian terms at the $1/{M^\ast}^3$ order, because $[1/{M^\ast}^2,\boldsymbol{\sigma}\cdot(\boldsymbol{\nabla}\Delta\times\mathbf{p})]\neq0$ unless $\boldsymbol{\nabla} S\parallel\boldsymbol{\nabla}\Delta$.
Here, $\boldsymbol{\nabla} S\parallel\boldsymbol{\nabla}\Delta$ means that the two gradients are collinear at each point, including antiparallel directions or a vanishing gradient, so $\boldsymbol{\nabla} S\times\boldsymbol{\nabla}\Delta=\boldsymbol{0}$.)
The spin-orbit contributions in Eq.~(10) of Ref.~\cite{Guo2020Phys.Rev.C101.024304}, together with $H_{\rm new}$, give the Hermitian anticommutator in Eq.~(\ref{eq:H2}).

In the spherical limit, Eq.~\eqref{eq:H3D} reduces to the earlier radial Hamiltonian.
The detailed comparisons with that result and with the result of the conventional SRG formulation are given in Appendix~\ref{app:A}.
When the $1/M$ expansion is treated consistently, the conventional FW and SRG Hamiltonians are unitarily equivalent \cite{Guo2019Chin.Phys.C43.114105}, although their individual operator terms can differ.
The finite-order $1/M^\ast$ and $1/M$ calculations below retain different higher-order contributions, so their spectra need not coincide.

\subsection{Single-particle densities}\label{sec:IIB}

For a Dirac single-particle wave function $\psi$, the corresponding single-particle vector and scalar densities are $\rho_v=\psi^\dagger\psi$ and $\rho_s=\psi^\dagger\beta\psi$.
In Ref.~\cite{Guo2020Phys.Rev.C101.024304}, the relativistic corrections were derived by transforming the density operators with the same unitary transformation $U$ as the Hamiltonian.
For a nucleon state, we write $U\psi=(\varphi,0)^{\rm T}$ to the accuracy considered here, neglecting higher-order contributions.

In the coordinate representation, the local density operators are
\begin{equation}\label{eq:localdensityops}
\hat\rho_v(\bm r)=\delta^{(3)}(\bm r'-\bm r),\qquad
\hat\rho_s(\bm r)=\beta\delta^{(3)}(\bm r'-\bm r),
\end{equation}
where $\bm r'$ is the coordinate of the wave function on which the operator acts and $\bm r$ is the point at which the density is evaluated.
Their transformed operators in the two-component space are
\begin{align}
\hat K_v(\bm r)&\equiv\big[U\hat\rho_v(\bm r)U^\dagger\big]_{11},\nonumber\\
\hat K_s(\bm r)&\equiv\big[U\hat\rho_s(\bm r)U^\dagger\big]_{11}.\label{eq:Kdefinitions}
\end{align}
Here, the subscript $11$ denotes the upper-left $2\times2$ block in the upper/lower-component decomposition.
The resulting operators $\hat K_v(\bm r)$ and $\hat K_s(\bm r)$ act on $\varphi$.
The local densities are obtained from
\begin{equation}\label{eq:Kexpectation}
\rho_a(\bm r)=\langle\varphi|\hat K_a(\bm r)|\varphi\rangle,\qquad a=v,s.
\end{equation}
We write $\delta_{\bm r}\equiv\delta^{(3)}(\bm r'-\bm r)$ and use $\boldsymbol{\nabla}'$ and $\boldsymbol{\nabla}$ for the full spatial gradients with respect to $\bm r'$ and $\bm r$, respectively.
In the operator expressions below, $\bm p=-i\boldsymbol{\nabla}'$, and the potentials and $M^\ast$ are evaluated at $\bm r'$.

Through order $1/{M^\ast}^3$, only the first two reconstituted FW steps, $U=e^{i\tilde\Lambda'}e^{i\tilde\Lambda}$, contribute to these blocks.
The BCH expansion of the local operators gives
\begin{align}\label{eq:Kexpansion}
\hat K_a(\bm r)=\,&\delta_{\bm r}-\frac12[\tilde\Lambda,[\tilde\Lambda,\hat\rho_a(\bm r)]]_{11} +i[\tilde\Lambda'_1,i[\tilde\Lambda,\hat\rho_a(\bm r)]]_{11},
\end{align}
where $\tilde\Lambda$ is given in Eq.~(\ref{eq:firstgenerator}), and $\tilde\Lambda'_1=-i[\tilde O,V]/(4{M^\ast}^2)$ is the leading $1/{M^\ast}^2$ part of the second generator.
The linear commutator with $\tilde\Lambda$ is off-diagonal in the Dirac blocks and does not contribute to the $11$ block.
Evaluating the commutators yields the following operators through the $1/{M^\ast}^3$ order:
\begin{align}
\hat K_v(\bm r)=\,&\delta_{\bm r}+\frac{{\boldsymbol{\nabla}'}^2\delta_{\bm r}}{8{M^\ast}^2} +\frac{1}{8}\left\{\frac{1}{{M^\ast}^2},\boldsymbol{\sigma}\cdot(\boldsymbol{\nabla}'\delta_{\bm r}\times\mathbf{p})\right\}\nonumber\\
&+\frac{(2\boldsymbol{\nabla}' V-\boldsymbol{\nabla}' S)\cdot\boldsymbol{\nabla}'\delta_{\bm r}}{8{M^\ast}^3},\label{eq:Kv}
\end{align}
and
\begin{align}
\hat K_s(\bm r)=\,&\delta_{\bm r}-\frac{1}{2}\mathbf{p}\cdot\frac{\delta_{\bm r}}{{M^\ast}^2}\mathbf{p}
+\frac{{\boldsymbol{\nabla}'}^2\delta_{\bm r}}{8{M^\ast}^2}\nonumber\\
&-\frac{1}{8}\left\{\frac{1}{{M^\ast}^2},\boldsymbol{\sigma}\cdot(\boldsymbol{\nabla}'\delta_{\bm r}\times\mathbf{p})\right\}\nonumber\\
&-\frac{1}{4}\left\{\frac{\delta_{\bm r}}{{M^\ast}^3},\boldsymbol{\sigma}\cdot(\boldsymbol{\nabla}'\Delta\times\mathbf{p})\right\}\nonumber\\
&-\frac{\delta_{\bm r}{\boldsymbol{\nabla}'}^2\Sigma}{4{M^\ast}^3}
-\frac{3\boldsymbol{\nabla}' S\cdot\boldsymbol{\nabla}'\delta_{\bm r}}{8{M^\ast}^3}.\label{eq:Ks}
\end{align}
We evaluate Eq.~(\ref{eq:Kexpectation}) in the coordinate representation and transfer derivatives from the delta function by integration by parts, with vanishing boundary terms.
For example, writing $\rho=\varphi^\dagger\varphi$, $\tau=\boldsymbol{\nabla}\varphi^\dagger\cdot\boldsymbol{\nabla}\varphi$, and $\bm{J}={\rm Im}[\varphi^\dagger(\boldsymbol{\nabla}\times\boldsymbol{\sigma})\varphi]$, the Laplacian term gives
\begin{equation}
\int {\rm d}^3r'\,\frac{\rho(\bm r')}{8{M^\ast(\bm r')}^2}
{\boldsymbol{\nabla}'}^2\delta^{(3)}(\bm r'-\bm r)\ =\boldsymbol{\nabla}^2\frac{\rho(\bm r)}{8{M^\ast(\bm r)}^2}.
\end{equation}
Thus, the resulting local densities are
\begin{align}
\rho_v=\,&\rho+\boldsymbol{\nabla}^2\frac{\rho}{8{M^\ast}^2}-\boldsymbol{\nabla}\cdot\frac{\bm{J}}{4{M^\ast}^2}-\boldsymbol{\nabla}\cdot\frac{(2\boldsymbol{\nabla} V-\boldsymbol{\nabla} S)\rho}{8{M^\ast}^3},\label{eq:rhov}\\
\rho_s=\,&\rho-\frac{\tau}{2{M^\ast}^2}+\boldsymbol{\nabla}^2\frac{\rho}{8{M^\ast}^2}+\boldsymbol{\nabla}\cdot\frac{\bm{J}}{4{M^\ast}^2}-\frac{\boldsymbol{\nabla}\Delta\cdot\bm{J}}{2{M^\ast}^3}\nonumber\\
&-\frac{\rho\boldsymbol{\nabla}^2\Sigma}{4{M^\ast}^3}+\frac{3}{8}\boldsymbol{\nabla}\cdot\frac{\rho\boldsymbol{\nabla} S}{{M^\ast}^3}.\label{eq:rhos}
\end{align}
In these local expressions, all quantities are evaluated at $\bm r$.
For a fixed $\varphi$, the density-operator corrections are $\rho_v-\rho$ and $\rho_s-\rho$.
Every correction to $\rho_v$ is in the form of a spatial divergence $\boldsymbol{\nabla}\cdot\bm F$, including $\boldsymbol{\nabla}^2f=\boldsymbol{\nabla}\cdot(\boldsymbol{\nabla} f)$.
Hence, its volume integral is a boundary flux that vanishes for bound states at infinity.
Therefore, $\int {\rm d}^3r\,(\rho_v-\rho)=0$ and the particle number is conserved while the local density changes.
Although Eqs.~(\ref{eq:rhov}) and (\ref{eq:rhos}) are accurate through the $1/{M^\ast}^3$ order,
in the numerical calculations, the factors $M^\ast$ should be kept inside the derivatives as written, which preserves the particle number exactly and retains some terms of higher order generated by differentiating these factors.
We use these compact expressions to compute the corrected single-particle densities and sum them over the occupied orbitals to obtain the total vector and scalar densities.
In spherical systems, Eqs.~(\ref{eq:rhov}) and (\ref{eq:rhos}) reproduce Eqs.~(46) and (52) of Ref.~\cite{Guo2020Phys.Rev.C101.024304}.

An independent check follows from functional derivatives with respect to the physical potentials.
On the one hand, at fixed $S$, one has $\delta\mathcal H_{\rm rFW}/\delta V(\bm r)=\hat K_v(\bm r)$ through order $1/{M^\ast}^3$.
On the other hand, at fixed $V$, the dependence of $U$ on $S$ also contributes, and thus
\begin{equation}\label{eq:scalarvariation}
\frac{\delta\mathcal H_{\rm rFW}}{\delta S(\bm r)}
=\hat K_s(\bm r)+[A_S(\bm r),\mathcal H_{\rm rFW}],
\end{equation}
where $A_S(\bm r)=\big[(\delta U/\delta S(\bm r))U^\dagger\big]_{11}$.
The commutator has zero expectation value in an eigenstate of $\mathcal H_{\rm rFW}$.
For normalized eigenstates, the Hellmann--Feynman theorem \cite{Feynman1939Phys.Rev.56.340} then gives
\begin{equation}\label{eq:HFenergy}
\delta\varepsilon=\int {\rm d}^3r\,\big[\rho_v(\bm r)\delta V(\bm r)+\rho_s(\bm r)\delta S(\bm r)\big].
\end{equation}
Thus, $\rho_v(\bm r)=\delta\varepsilon/\delta V(\bm r)$ at fixed $S$, and $\rho_s(\bm r)=\delta\varepsilon/\delta S(\bm r)$ at fixed $V$.
These relations hold in both the Dirac and Schr\"odinger pictures, order by order when the Hamiltonian, states, and density operators are treated consistently.

Commutators involving the spin matrices in the BCH expansion give the following contribution to the transformed density operators:
\begin{align}
\delta \hat K(\bm r)={}&\frac{i}{8{M^\ast}^3}\boldsymbol{\sigma}\cdot(\boldsymbol{\nabla}'\delta_{\bm r}\times\boldsymbol{\nabla}' S) \nonumber\\
&-\frac{i}{4{M^\ast}^3}\boldsymbol{\sigma}\cdot(\boldsymbol{\nabla}' V\times\boldsymbol{\nabla}'\delta_{\bm r}).
\end{align}
It vanishes in the spherical radial reduction of Ref.~\cite{Guo2020Phys.Rev.C101.024304} and is already included in both Eqs.~(\ref{eq:Kv}) and (\ref{eq:Ks}).
To illustrate the consequence of omitting it, we define the incomplete operators $\hat K_a^{\rm omit}(\bm r)=\hat K_a(\bm r)-\delta \hat K(\bm r)$, with $a=v,s$.
Their expectation values define densities $\rho_a^{\rm omit}$ by the same relation as Eq.~(\ref{eq:Kexpectation}).
Integration by parts gives
\begin{equation}\label{eq:densityomission}
\rho_a^{\rm omit}=\rho_a+\frac{i}{8}\boldsymbol{\nabla}\cdot\left[\frac{(\boldsymbol{\nabla} S+2\boldsymbol{\nabla} V)\times\bm{s}}{{M^\ast}^3}\right],
\end{equation}
where $\bm{s}=\varphi^\dagger\boldsymbol{\sigma}\varphi$ and $\rho_a$ is the complete real density in Eqs.~(\ref{eq:rhov}) and (\ref{eq:rhos}).
The second term on the right-hand side is the spurious imaginary error caused by omitting $\delta \hat K(\bm r)$.
Restoring $\delta \hat K(\bm r)$ contributes the negative of this error and recovers $\rho_a$.
All density calculations below use the complete expressions~(\ref{eq:rhov}) and (\ref{eq:rhos}).
The spurious term vanishes for the axially symmetric orbitals specified in Sec.~\ref{sec:IIC} and for sums over time-reversal partners, but it need not vanish for a general single-particle state.

\subsection{Axially symmetric systems}\label{sec:IIC}

We use cylindrical coordinates $(r_\perp,\phi,z)$, where the $z$ axis is the symmetry axis, $r_\perp=\sqrt{x^2+y^2}$, and $\phi$ is the azimuthal angle.
The spatial derivatives in the Hamiltonian and densities are evaluated in these cylindrical coordinates.
For axially symmetric potentials $S(r_\perp,z)$ and $V(r_\perp,z)$ that are even in $z$, the angular momentum projection $\Omega$ on the symmetry axis and the parity $\pi$ are good quantum numbers. 
The upper component reads $\varphi=(f_+e^{i(\Omega-1/2)\phi},f_-e^{i(\Omega+1/2)\phi})^{\rm T}/\sqrt{2\pi}$, where $f_\pm(r_\perp,z)$ are real.

In this case, $\boldsymbol{\nabla} V\times\boldsymbol{\nabla} S=w\,\hat{\bm{\phi}}$ with $w=\partial_zV\partial_\perp S-\partial_\perp V\partial_zS$.
Here, $\hat{\bm{\phi}}$ is the azimuthal unit vector pointing in the direction of increasing $\phi$, and $\partial_\perp\equiv\partial/\partial r_\perp$ and $\partial_z\equiv\partial/\partial z$.
The matrix elements of $H_{\rm new}$ between such states read
\begin{equation}\label{eq:HnewME}
\langle a|H_{\rm new}|b\rangle=\delta_{\Omega_a,\Omega_b}\frac{1}{8}\int r_\perp{\rm d}r_\perp{\rm d}z\,\frac{w}{{M^\ast}^3}\left(f_+^af_-^b-f_-^af_+^b\right),
\end{equation}
with the Kronecker delta $\delta_{\Omega_a,\Omega_b}$.
The diagonal matrix elements vanish, so that $H_{\rm new}$ does not contribute to the single-particle energies at first order.
However, the off-diagonal matrix elements of $H_{\rm new}$ form a real antisymmetric matrix, and without $H_{\rm new}$ the Hamiltonian matrix in a basis is not symmetric.
The local densities in Eqs.~(\ref{eq:rhov}) and (\ref{eq:rhos}) are evaluated with $\rho=\left(f_+^2+f_-^2\right)/{2\pi}$ and the corresponding expressions for $\tau$ and $\bm{J}$ in cylindrical coordinates.
Here, $\bm{J}$ has only the $r_\perp$ and $z$ components.

\section{Numerical details}\label{sec:III}

In order to benchmark the reconstituted FW transformation in deformed systems, the Dirac equation is solved in the axially symmetric harmonic-oscillator (HO) basis \cite{Gambhir1990Ann.Phys.198.132}.
The basis is truncated at $N=n_z+2n_r+|\Lambda|\le N_F$ for the upper components and at $N\le N_F+1$ for the lower components of the Dirac single-particle wave functions.
Here, $n_z$ and $n_r$ are the axial and radial HO quantum numbers, respectively, and $\Lambda$ is the orbital angular-momentum projection on the symmetry axis.
Thus, $N_F$ specifies the maximum oscillator quantum number of the upper-component basis.
The extra shell accommodates the $N\to N\pm1$ coupling induced by $\boldsymbol{\sigma}\cdot\mathbf{p}$ and avoids spurious states from an unbalanced truncation.
The Dirac solutions, labeled ``Exact'' in the figures and tables, serve as benchmarks.

The eigenvalue equation $\mathcal H^{(2)}\varphi_k^{(2)}=\varepsilon_k^{(2)}\varphi_k^{(2)}$, with $\mathcal H^{(2)}=\mathcal{H}_{\rm rFW,0}+\mathcal{H}_{\rm rFW,1}+\mathcal{H}_{\rm rFW,2}$, is solved in the same basis.
We treat \(\mathcal H_{\rm rFW,3}\) to first order in perturbation theory. 
The resulting energy is \(\varepsilon_k^{(3)}=\varepsilon_k^{(2)}+\langle k|\mathcal H_{\rm rFW,3}|k\rangle\), where \(|k\rangle\) denotes the eigenstate \(\varphi_k^{(2)}\) of \(\mathcal H^{(2)}\). 
We use the corresponding first-order wave function to calculate the densities,
\begin{equation}\label{eq:wfPT}
\varphi_k=\mathcal N_k\left[\varphi_k^{(2)}+\sum_{n\ne k}\varphi_n^{(2)}\frac{\langle n|\mathcal H_{\rm rFW,3}|k\rangle}{\varepsilon_k^{(2)}-\varepsilon_n^{(2)}}\right],
\end{equation}
where \(\mathcal N_k\) normalizes \(\varphi_k\) to unity.
This is the first-order perturbative treatment used in Refs.~\cite{Guo2019Phys.Rev.C99.054324, Guo2020Phys.Rev.C101.024304}, with some higher-order effects retained by normalization.
The densities require both the first-order wave-function correction in Eq.~(\ref{eq:wfPT}) and the density-operator corrections in Eqs.~(\ref{eq:rhov}) and (\ref{eq:rhos}).
If the level spacing is comparable to the kinetic energy scale $p^2/(2M^\ast)$, a matrix element of the term quartic in momentum in $\mathcal H_{\rm rFW,3}$ produces a wave-function admixture of order $p^2/{M^\ast}^2$.
Here $p$ denotes a characteristic single-particle momentum.
Interference of this admixture with the unperturbed wave function contributes to the density at the same order in $1/M^\ast$ as the leading density-operator corrections.

Throughout the main text, we compare the nondegenerate first-order energies with the exact Dirac energies.
Near an avoided crossing, the off-diagonal matrix element of $\mathcal H_{\rm rFW,3}$ can become comparable to the spacing between two $\mathcal H^{(2)}$ levels with the same $\Omega^\pi$.
Mixing can then shift the energies appreciably relative to their first-order values.
Appendix~\ref{app:crossing} examines one such case by diagonalizing $\mathcal H^{(2)}+\mathcal H_{\rm rFW,3}$ in a small subspace of nearby states and comparing the resulting energies with the first-order and exact Dirac energies.

For both the Dirac and reconstituted FW Hamiltonians, the matrix elements are evaluated with 60 Gauss-Hermite points for $\xi=z/b_z$ and 60 Gauss-Laguerre points for $\eta=r_\perp^2/b_\perp^2$, while the azimuthal integration is performed analytically.
Here, $b_z$ and $b_\perp$ are the axial and radial oscillator lengths, respectively.
Within each $\Omega^\pi$ block, states from the two calculations are paired one-to-one using overlaps between the normalized Dirac upper components and the reconstituted FW wave functions.
The third-order energy comparisons use the eigenstates $\varphi_k^{(2)}$ for this pairing.
Both calculations use the reference oscillator length $b_0=\sqrt{\hbar/(M\omega_0)}$, with $\hbar\omega_0=41A^{-1/3}$~MeV.

Similarly to Refs.~\cite{Guo2019Phys.Rev.C99.054324, Guo2020Phys.Rev.C101.024304}, the Woods-Saxon forms are used for the potentials, $\Sigma=\Sigma_0f$ and $\Delta=\Delta_0f$, with $\Sigma_0=-66.0$~MeV, $\Delta_0=650.0$~MeV, the diffuseness $a=0.6$~fm, and the nucleon mass $M=939.0$~MeV.
The deformation is introduced through the radius,
\begin{equation}\label{eq:WS}
f=\left\{1+\exp\left[\frac{r-R_0[1+\beta_2Y_{20}(\theta)s(r)]}{a}\right]\right\}^{-1},
\end{equation}
with $s(r)=1-e^{-r^2/r_c^2}$ and $r_c=2$~fm.
The factor $s(r)$ regularizes the angular dependence near the origin and is close to unity at the nuclear surface.
The radius is $R_0=1.1815A^{1/3}$~fm.
For $^{208}$Pb, this gives $R_0=7.0$~fm, as in Refs.~\cite{Guo2019Phys.Rev.C99.054324, Guo2020Phys.Rev.C101.024304}.
The deformed calculations below use $^{154}$Sm ($Z=62$), with $R_0=6.33$~fm.
This well-deformed rare-earth nucleus provides a common test case for the Woods-Saxon and self-consistent RMF potentials.
In contrast to Refs.~\cite{Li2010Phys.Rev.C81.034311, Guo2014Phys.Rev.Lett.112.062502}, where the quadrupole deformation enters the potential through a term linear in $\beta_2$, the quadrupole deformation enters in the present case through the radius inside the Woods-Saxon function~(\ref{eq:WS}), giving a nonlinear dependence on $\beta_2$ while keeping $0<f<1$.
The present treatment keeps \(M^\ast\) away from zero as the deformation varies.
For the comparison in Fig.~\ref{fig3}, the exact Dirac, reconstituted FW, and conventional SRG calculations all use the scalar and vector potentials constructed from the Woods-Saxon form factor in Eq.~(\ref{eq:WS}).

For Figs.~\ref{fig2}, \ref{fig4}, and \ref{fig5}, the quadrupole deformation is varied from $\beta_2=-0.3$ to $0.5$ in steps of $0.025$, refined to $0.005$ near local minima of the energy gaps between neighboring levels with the same $\Omega^\pi$, giving 93 points.
A spherical HO basis with $N_F=24$ is used at all 93 values of $\beta_2$, so that the wave functions at different deformations can be compared.
At each endpoint, we test basis convergence for levels with $\varepsilon^{\rm Dirac}<-1$~MeV. Raising $N_F$ to 28 or using a deformed basis at $N_F=24$ changes $\varepsilon^{\rm Dirac}$ by less than $3$~keV and the third-order difference $\varepsilon^{\rm rFW}-\varepsilon^{\rm Dirac}$ by less than $7$~keV.
The comparison of the reconstituted FW and conventional SRG expansions in Fig.~\ref{fig3} uses 17 different values of $\beta_2$ with $N_F=20$ and $24$ in a deformed basis, in steps of $0.05$.
Both methods use the same basis and perturbative prescription at each point.
For the deformed-basis Woods-Saxon calculations, the oscillator lengths are $b_\perp=b_0q^{-1/6}$ and $b_z=b_0q^{1/3}$, with $q=\exp[3\sqrt{5/(16\pi)}\beta_2]$.
The density maps in Fig.~\ref{fig6} and the density moments in Table~\ref{tab:mom} are calculated with $N_F=24$.
The maximum absolute deviations from the Dirac densities reported in Table~\ref{tab:rmf} are evaluated on the spatial grid using $N_F=28$.

\section{Results and Discussion}\label{sec:IV}

\subsection{Spherical limit}\label{sec:IVA}

\begin{figure}
  \includegraphics[width=\columnwidth]{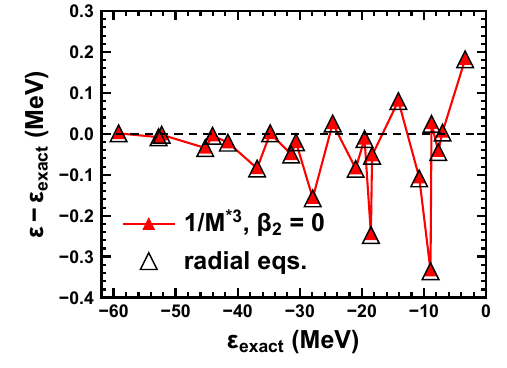}
  \caption{Discrepancy between the neutron single-particle energies obtained by the reconstituted FW transformation at the $1/{M^\ast}^3$ order and the exact ones as a function of the single-particle energy, for the spherical Woods-Saxon potential of Ref.~\cite{Guo2020Phys.Rev.C101.024304}.
  Filled triangles: present calculations in the HO basis with $\beta_2=0$.
  Open triangles: radial equations of Ref.~\cite{Guo2020Phys.Rev.C101.024304} solved by the shooting method.}\label{fig1}
\end{figure}

As shown in Sec.~\ref{sec:IIA}, the present formalism reduces to that of Ref.~\cite{Guo2020Phys.Rev.C101.024304} for $\beta_2=0$.
As a numerical check of the implementation in the HO basis, the discrepancies at the $1/{M^\ast}^3$ order are shown in Fig.~\ref{fig1} for the spherical Woods-Saxon potential with $R_0=7.0$~fm, i.e., the potential for neutrons in $^{208}$Pb in Ref.~\cite{Guo2020Phys.Rev.C101.024304}, together with the results of the radial equations of Ref.~\cite{Guo2020Phys.Rev.C101.024304} solved in coordinate space by the shooting method \cite{Meng1998Nucl.Phys.A635.3--42}.
It can be seen that the two calculations coincide, with differences of about $2$~keV at most, and reproduce Fig.~1(b) of Ref.~\cite{Guo2020Phys.Rev.C101.024304}.

\subsection{Single-particle energies in deformed systems}\label{sec:IVB}

\begin{figure*}[t]
  \includegraphics[width=\textwidth]{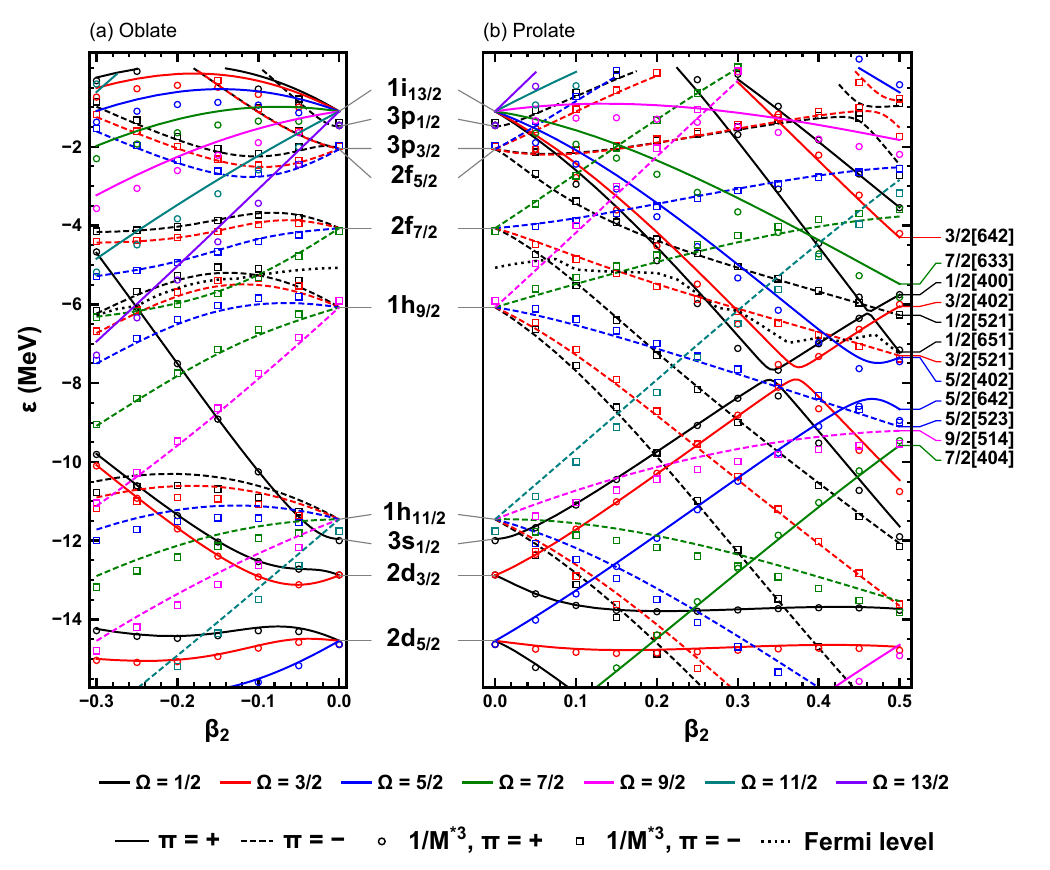}
  \caption{Neutron single-particle levels as functions of the quadrupole deformation parameter $\beta_2$ for the axially deformed Woods-Saxon potential of $^{154}$Sm.
  All bound states within $-15.5<\varepsilon^{\rm Dirac}<-0.5$~MeV are included.
  The lines represent the exact Dirac levels, with colors indicating $\Omega$. Solid and dashed lines correspond to positive and negative parity, respectively.
  The results of the reconstituted FW transformation at the $1/{M^\ast}^3$ order are shown with open circles (squares) for positive (negative) parity.
  The dotted line is the Fermi level for $N=92$.
  The oblate and prolate sides share the spherical orbital labels in the central gap, with guide lines to the exact energies at $\beta_2=0$.
  The Nilsson notations $\Omega[Nn_z\Lambda]$ \cite{Nilsson1955} of the levels within $3$~MeV of the Fermi level at $\beta_2=0.5$ are marked on the right.
  The colored guides connect these labels to the exact Dirac endpoints.}\label{fig2}
\end{figure*}

The neutron single-particle levels for the axially deformed potential of $^{154}$Sm are shown as functions of $\beta_2$ in Fig.~\ref{fig2}.
The reconstituted FW energies include the nondegenerate first-order correction from $\mathcal H_{\rm rFW,3}$.
On the scale of Fig.~\ref{fig2}, the results of the reconstituted FW transformation at the $1/{M^\ast}^3$ order closely follow the exact levels throughout the deformation interval, for both down-sloping and up-sloping levels.
The possible loss of uniform perturbative accuracy near avoided crossings is examined separately in Appendix~\ref{app:crossing}.

\begin{figure*}
  \includegraphics[width=\textwidth]{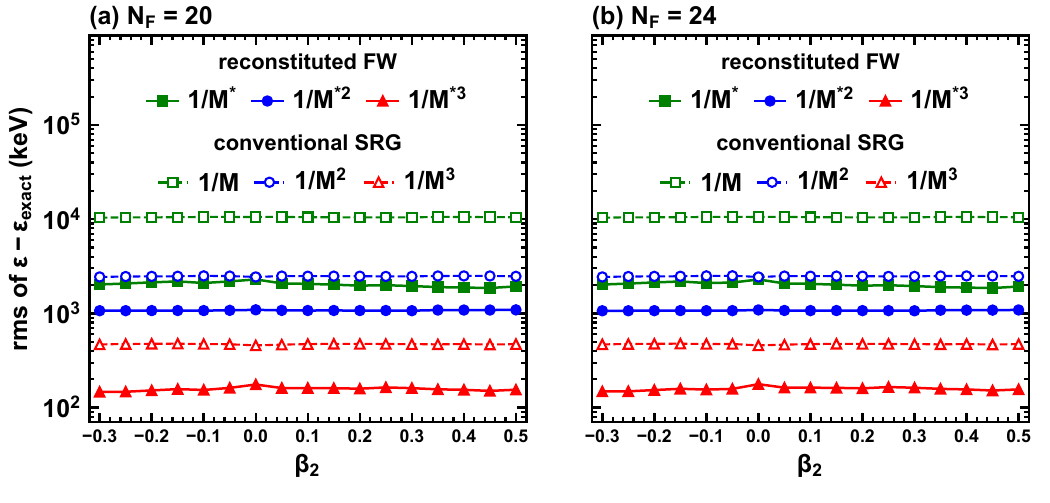}
  \caption{Root-mean-square (rms) deviations of the neutron single-particle energies from the exact ones as functions of $\beta_2$, for the levels with $\varepsilon^{\rm Dirac}<-1$~MeV.
  The filled symbols with solid lines denote the reconstituted FW transformation at the $1/M^\ast$, $1/{M^\ast}^2$, and $1/{M^\ast}^3$ orders, while the open symbols with dashed lines denote the conventional SRG method of Ref.~\cite{Guo2014Phys.Rev.Lett.112.062502} at the $1/M$, $1/M^2$, and $1/M^3$ orders.
  All calculations use the same deformed HO basis with (a) $N_F=20$ and (b) $N_F=24$.}\label{fig3}
\end{figure*}

Figure~\ref{fig3}(a) shows the rms deviations from the exact Dirac energies for the 17 different values of $\beta_2$ using a deformed HO basis with $N_F=20$.
At each deformation, we include all Dirac levels with $\varepsilon^{\rm Dirac}<-1$~MeV.
The number of included levels ranges from 57 to 63 as $\beta_2$ varies.
For comparison, the results of the conventional SRG method, i.e., the operator $H_P$ of Ref.~\cite{Guo2014Phys.Rev.Lett.112.062502} truncated at the $1/M$, $1/M^2$, and $1/M^3$ orders, are also shown.
It can be seen that the rms deviations of the reconstituted FW transformation decrease from about $2$~MeV at the $1/M^\ast$ order and $1.1$~MeV at the $1/{M^\ast}^2$ order to $147$--$175$~keV at the $1/{M^\ast}^3$ order.
In contrast, those of the conventional SRG method are about $10.5$, $2.5$, and $0.47$~MeV, respectively.
The rms deviations for the reconstituted FW transformation are thus smaller than those for conventional SRG by factors of about $5$, $2.3$, and $3$ at first, second, and third order, respectively.
At third order, the largest absolute single-particle energy errors across the 17 values of $\beta_2$ for $N_F=20$ are $363$~keV for the reconstituted FW transformation and $920$~keV for the conventional SRG method.
For conventional SRG, the mean signed error over the included levels at each deformation ranges from $-377$ to $-327$~keV, indicating systematic overbinding.
The rms deviations in Fig.~\ref{fig3} show no systematic increase with deformation for either method.
The third-order rms deviation obtained with the reconstituted FW transformation is largest at $\beta_2=0$.
Similar results are obtained with $N_F=24$ in Fig.~\ref{fig3}(b), confirming the weak dependence of this comparison on the basis size.
This shows that the much faster convergence of the expansion in powers of $1/M^\ast$ found in spherical systems \cite{Guo2019Phys.Rev.C99.054324, Guo2020Phys.Rev.C101.024304} holds also in deformed systems.

\begin{figure}[!t]
  \includegraphics[width=\columnwidth]{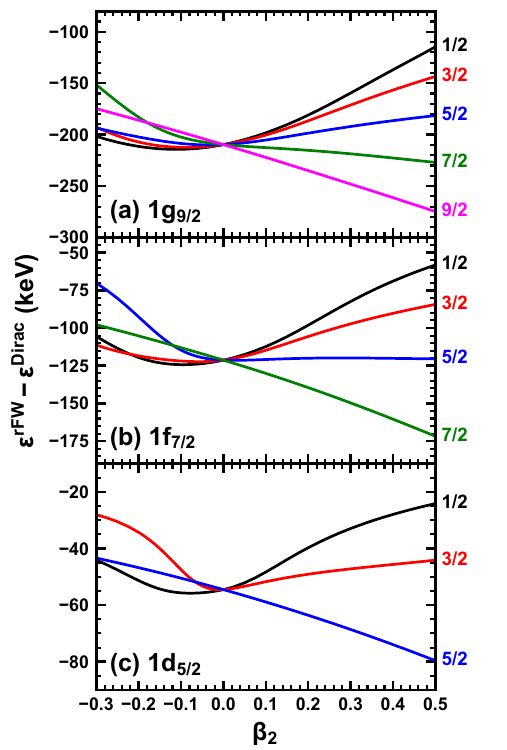}
  \caption{Differences between the reconstituted FW and exact Dirac single-particle energies, $\varepsilon^{\rm rFW}-\varepsilon^{\rm Dirac}$, as functions of $\beta_2$, for the members of the (a) $1g_{9/2}$, (b) $1f_{7/2}$, and (c) $1d_{5/2}$ spherical orbitals.
  All members remain bound and can be continuously tracked throughout the deformation interval, with $\Omega$ indicated on the right.
  The energies include the first-order perturbative correction from $\mathcal H_{\rm rFW,3}$ to the eigenvalues of $\mathcal H^{(2)}$.
  Note the different vertical scales.}\label{fig4}
\end{figure}

As a separate consistency check, we perform calculations in a fixed spherical HO basis with $N_F=24$ at the $93$ values of $\beta_2$ used for Figs.~\ref{fig2}, \ref{fig4}, and \ref{fig5}.
At each deformation, the same Dirac-energy cutoff includes $56$--$63$ levels.
For these levels, the third-order reconstituted FW rms deviation ranges from $146$ to $177$~keV as $\beta_2$ varies.
The largest absolute error of these reconstituted FW energies across these $93$ values of $\beta_2$ is $365$~keV.
The $\Omega^\pi=9/2^+$ branch originating from $1i_{13/2}$ gives this maximum and is already overbound by $357$~keV at $\beta_2=0$.

Figure~\ref{fig4} shows the differences between the reconstituted FW and exact Dirac single-particle energies at the $1/{M^\ast}^3$ order for the $1g_{9/2}$, $1f_{7/2}$, and $1d_{5/2}$ multiplets.
The Dirac states are tracked by wave-function overlaps between neighboring deformation points within each $\Omega^\pi$ block.
These are three members of the $n=1$, $j=l+1/2$ sequence, and every state remains bound and can be followed continuously throughout the interval.
At $\beta_2=0$, the discrepancies are $-210$, $-121$, and $-54$~keV, respectively.
The increasing overbinding with $l$ is consistent with the spherical results of Ref.~\cite{Guo2020Phys.Rev.C101.024304}.
As the nucleus deforms, each multiplet splits smoothly into branches with different values of $\Omega$.
On the prolate side, the overbinding of the members with low $\Omega$ decreases, e.g., to $-115$~keV for $\Omega=1/2$ of $1g_{9/2}$ at $\beta_2=0.5$, while that of the members with high $\Omega$ increases, e.g., to $-275$~keV for $\Omega=9/2$.
On the oblate side, the splitting is weaker.
The largest spreads within the $1g_{9/2}$, $1f_{7/2}$, and $1d_{5/2}$ families are about $160$, $113$, and $56$~keV, respectively.
This regular deformation dependence does not imply a uniformly accurate eigenvalue expansion near avoided crossings, whose local limitations are examined in Appendix~\ref{app:crossing}.
As discussed in Ref.~\cite{Guo2020Phys.Rev.C101.024304}, the large-$l$ states show the biggest discrepancies due to the terms proportional to $p^2$ at the next order, and a possible way to improve the results further is to derive the $1/{M^\ast}^4$-order terms.

\subsection{Pseudospin symmetry in deformed systems}\label{sec:IVC}

\begin{figure*}[t]
  \includegraphics[width=\textwidth]{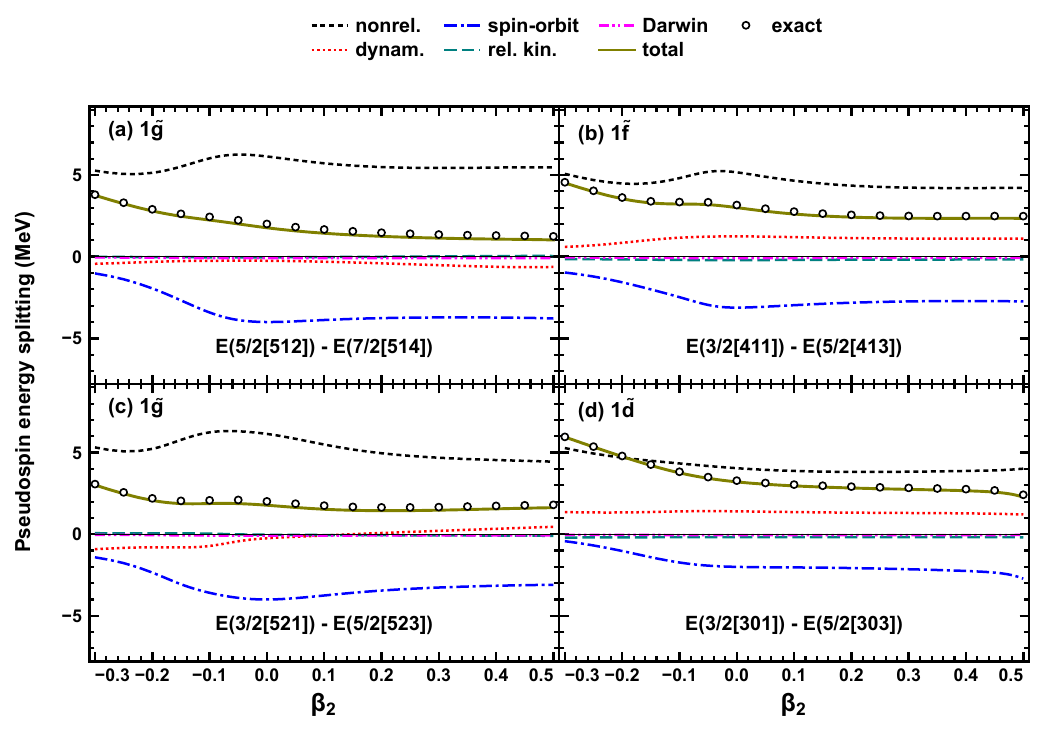}
  \caption{Pseudospin energy splittings as functions of $\beta_2$ for the doublets (a) $5/2[512]$ and $7/2[514]$, (b) $3/2[411]$ and $5/2[413]$, (c) $3/2[521]$ and $5/2[523]$, and (d) $3/2[301]$ and $5/2[303]$, decomposed into the contributions of the non-relativistic term, the dynamical term, the spin-orbit term, the relativistic modification of kinetic energy, and the Darwin term at the $1/{M^\ast}^3$ order.
  The total splittings are shown with the solid lines, and the exact ones with the open circles.
  The Nilsson labels are assigned at $\beta_2=0.3$, and each state is continued along its adiabatic energy branch.}\label{fig5}
\end{figure*}

As in Ref.~\cite{Guo2014Phys.Rev.Lett.112.062502}, the single-particle energy can be decomposed into the contributions of the individual terms, which are Hermitian here.
The non-relativistic term $\Sigma+p^2/2M$, the dynamical term $\mathbf{p}\cdot(\frac{1}{2M^\ast}-\frac{1}{2M})\mathbf{p}$, the spin-orbit term in Eq.~(\ref{eq:H2}), the relativistic modification of kinetic energy $-\frac{1}{8}p^2\frac{1}{{M^\ast}^3}p^2$, and the Darwin term including the gradient terms of Eq.~(\ref{eq:H3}) are evaluated with the eigenstates of $\mathcal{H}_{\rm rFW,0}+\mathcal{H}_{\rm rFW,1}+\mathcal{H}_{\rm rFW,2}$, and their sum gives the energy at the $1/{M^\ast}^3$ order.
The pseudospin energy splittings of four doublets are shown in Fig.~\ref{fig5} in the same format as Fig.~3 of Ref.~\cite{Guo2014Phys.Rev.Lett.112.062502}, together with the exact splittings, which were not available there.
The Nilsson labels specify the states at $\beta_2=0.3$.
Each Dirac level is continued along its adiabatic eigenvalue branch within the same $\Omega^\pi$ block.
At each deformation, the reconstituted FW state is paired with the Dirac state by wave-function overlap, which exceeds $0.99$ for all points shown.
The individual contributions refer to this particular representation and decomposition of the reconstituted FW Hamiltonian.
It can be seen that the total splittings at the $1/{M^\ast}^3$ order follow the exact ones closely, with the largest differences of $235$, $157$, $235$, and $149$~keV for the doublets in Panels (a)--(d), respectively.
The pseudospin splittings of $1$--$6$~MeV result from a cancellation between the non-relativistic term, which contributes about $4$--$6$~MeV, and the spin-orbit term, which contributes about $-0.4$ to $-4$~MeV.
The dynamical term contributes up to $\pm1.4$~MeV, and its sign depends on the doublet, while the relativistic modification of kinetic energy and the Darwin term are less than $0.3$~MeV.
These features are similar to those found in Ref.~\cite{Guo2014Phys.Rev.Lett.112.062502} with the conventional expansion.
In the present framework, the dynamical term is resummed to all orders in $S/M$, and all the terms are Hermitian also for potentials with $\boldsymbol{\nabla} S\nparallel\boldsymbol{\nabla}\Delta$.
We also examined four spin doublets and found that the calculated splittings agree with the exact Dirac values to within $0.4$~MeV.

\subsection{Single-particle densities}\label{sec:IVD}

\begin{figure*}
  \includegraphics[width=\textwidth]{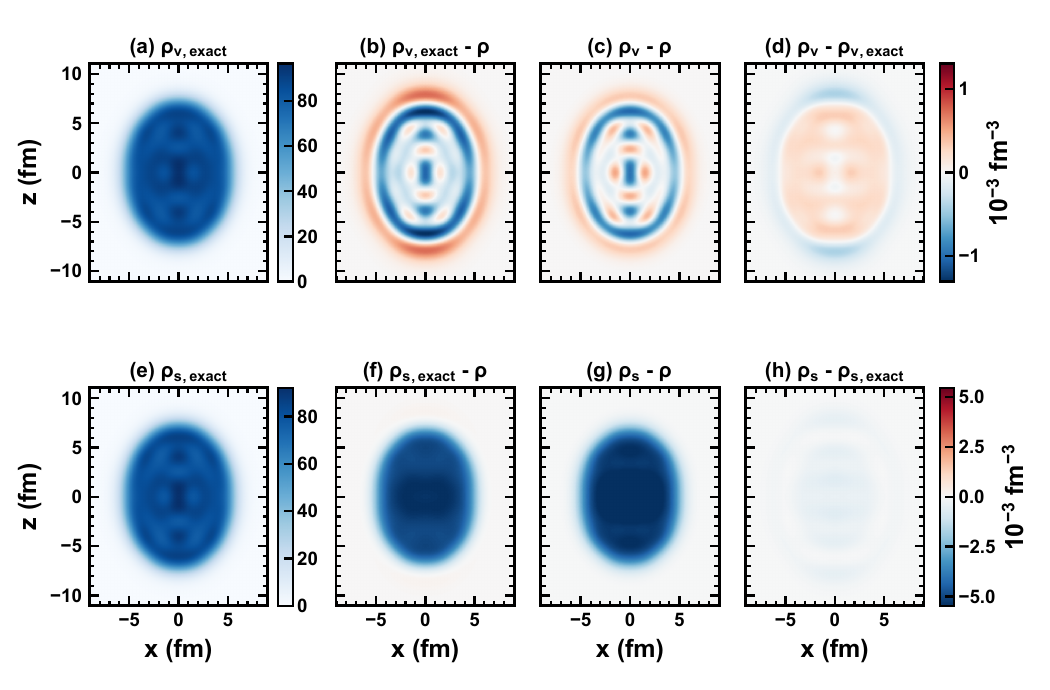}
  \caption{Total neutron densities for the axially deformed potential of $^{154}$Sm at $\beta_2=0.3$ in the $(x,z)$ plane, in units of $10^{-3}$~fm$^{-3}$.
  Upper (lower) panels: vector (scalar) density.
  (a), (e) Exact densities.
  (b), (f) Differences between the exact densities and the uncorrected total neutron density $\rho$.
  (c), (g) Relativistic corrections in the compact convention of Eqs.~(\ref{eq:rhov}) and (\ref{eq:rhos}).
  (d), (h) Discrepancies between the corrected and the exact densities.
  Panels (b)--(d) and (f)--(h) share the same color scale in each row.}\label{fig6}
\end{figure*}

\begin{table}
\caption{Moments of the total neutron densities for the axially deformed Woods-Saxon potential of $^{154}$Sm at $\beta_2=0.3$ (WS) and for its frozen self-consistent RMF potential (NL3): $\langle r^2\rangle_v$ and $Q_{20,v}=\int(2z^2-r_\perp^2)\rho_v\,{\rm d}^3r$ of the vector density, and the integral of the scalar density. ``Without corr.'' and ``With corr.'' denote results obtained without and with the density-operator corrections, respectively. The corrections are evaluated in the compact form of Eqs.~(\ref{eq:rhov}) and (\ref{eq:rhos}) through order $1/{M^\ast}^3$. The two reconstituted FW results use the same normalized wave functions from Eq.~(\ref{eq:wfPT}). All results are calculated with $N_F=24$.}\label{tab:mom}
\begin{ruledtabular}
\begin{tabular}{llccc}
& & $\langle r^2\rangle_v$ (fm$^2$) & $Q_{20,v}$ (fm$^2$) & $\int\rho_s\,{\rm d}^3r$\\
\hline
WS  & Exact          & 27.269 & 996.4 & 88.165\\
    & Without corr.  & 27.128 & 991.5 & 92.000\\
    & With corr.     & 27.190 & 991.8 & 87.758\\
\hline
NL3 & Exact          & 27.978 & 923.2 & 88.199\\
    & Without corr.  & 27.804 & 917.9 & 92.000\\
    & With corr.     & 27.870 & 917.8 & 87.770\\
\end{tabular}
\end{ruledtabular}
\end{table}

For the densities, the deformation brings in a new aspect.
Figure~\ref{fig6} shows the total neutron densities at $\beta_2=0.3$ in the $(x,z)$ plane, together with the uncorrected differences, the relativistic density-operator corrections, and the remaining discrepancies. Here, $\rho=\sum_{k\in{\rm occ}}\varphi_k^\dagger\varphi_k$ denotes the uncorrected density summed over all occupied neutron states.
The difference $\rho_{v(s),\textrm{exact}}-\rho$ contains both the missing picture-change effects and the error in the approximate reconstituted FW wave functions.
The operator correction itself is the difference between the corrected density and $\rho$, evaluated with the same wave functions.
For the vector density, the uncorrected difference in Panel (b) reaches $1.3\times10^{-3}$~fm$^{-3}$, which corresponds to a relative discrepancy of $1.3\%$ with respect to the central density.
It follows the shell structure in the interior and forms a layer at the surface, where the exact density is lower inside and higher outside.
The relativistic corrections in Panel (c) reproduce this pattern, and the remaining discrepancy in Panel (d) is at most $0.4\times10^{-3}$~fm$^{-3}$ and smooth over the whole nucleus.
For the scalar density, the uncorrected difference in Panel (f) is about $-5.5\times10^{-3}$~fm$^{-3}$ in the whole interior.
The dominant correction is the term $-\tau/2{M^\ast}^2$ in Eq.~(\ref{eq:rhos}).
With the corrections, the remaining discrepancy in Panel (h) is reduced by an order of magnitude, to at most $0.6\times10^{-3}$~fm$^{-3}$.
On the uniform $(x,z)$ grid of the figure, the root-mean-square of the remaining discrepancy is $39\%$ and $8\%$ of that of the uncorrected difference for the vector and scalar densities, respectively.
As in the spherical case \cite{Guo2020Phys.Rev.C101.024304}, the corrections up to the $1/{M^\ast}^2$ order account for most of the effects.
For reference, retaining the derivatives of $M^\ast$ in the compact form rather than re-expanding them strictly through third order changes the local densities by at most $0.041\times10^{-3}$~fm$^{-3}$ for $\rho_v$ and $0.065\times10^{-3}$~fm$^{-3}$ for $\rho_s$ in this calculation.
This difference measures the sensitivity to the retained higher-order terms, rather than the full truncation error.

The corresponding moments are listed in Table~\ref{tab:mom}.
For the Woods-Saxon potential, the uncorrected $\langle r^2\rangle_v$ differs from the exact value by $0.141$~fm$^2$.
The density-operator corrections increase it by $0.062$~fm$^2$, leaving a difference of $0.079$~fm$^2$.
For the NL3 potential, the corresponding differences are $0.174$, $0.066$, and $0.108$~fm$^2$, respectively.
These residuals contain errors from the Hamiltonian and density-operator truncations.

The vector quadrupole moment receives a small net density-operator correction in the two cases studied here.
The Darwin-like term $\boldsymbol{\nabla}^2(\rho/8{M^\ast}^2)$ does not contribute to any multipole moment, since $\int r^lY_{lm}\boldsymbol{\nabla}^2F\,{\rm d}^3r=\int F\boldsymbol{\nabla}^2(r^lY_{lm})\,{\rm d}^3r=0$.
The other terms, however, give
\begin{equation}\label{eq:Qcorr}
\delta Q_{20,v}=\int {\rm d}^3r\left[\frac{\bm J}{4{M^\ast}^2}+\frac{(2\boldsymbol{\nabla} V-\boldsymbol{\nabla} S)\rho}{8{M^\ast}^3}\right]\cdot\boldsymbol{\nabla} q_{20},
\end{equation}
with $q_{20}=2z^2-r_\perp^2$.
The spin-current and potential-gradient contributions are $+0.375$ and $-0.054$~fm$^2$ for WS, and $-0.095$ and $-0.013$~fm$^2$ for NL3.
Their small sums, about $+0.32$ and $-0.11$~fm$^2$, are numerical properties of these potentials and occupied configurations, rather than a general cancellation of the full quadrupole correction.
The corrected $Q_{20,v}$ still differs from the exact value by about $0.5\%$--$0.6\%$.
For the scalar density, the integral is reduced from $92$ to $87.76$ by the corrections, which is within $0.5\%$ of the exact value $88.17$.

\subsection{Self-consistent potentials and the new term}\label{sec:IVE}

\begin{table}
\caption{Results for the Woods-Saxon potential at $\beta_2=0.3$ (WS) and for the frozen self-consistent RMF potentials of $^{154}$Sm with NL3: rms deviations of the single-particle energies from the exact ones (levels with $\varepsilon<-1$~MeV), the largest matrix element of $H_{\rm new}$ between bound states, and the largest discrepancies of the total neutron densities without and with the relativistic corrections up to the $1/{M^\ast}^3$ order (in $10^{-3}$~fm$^{-3}$). The HO basis with $N_F=24$ is used for the energies, and $N_F=28$ for the densities.}\label{tab:rmf}
\begin{ruledtabular}
\begin{tabular}{lccc}
& WS, $n$ & NL3, $n$ & NL3, $p$\\
\hline
rms, $1/M^\ast$ (keV)        & 1948 & 2252 & 2165\\
rms, $1/{M^\ast}^2$ (keV)    & 1065 & 1044 & 968\\
rms, $1/{M^\ast}^3$ (keV)    & 162  & 200  & 187\\
$\max|\langle a|H_{\rm new}|b\rangle|$ (keV) & 0 & 0.30 & 0.11\\
$\rho_v$: without / with corr. & 1.32 / 0.42 & 2.67 / 1.20 & \\
$\rho_s$: without / with corr. & 5.46 / 0.66 & 7.01 / 0.72 & \\
\end{tabular}
\end{ruledtabular}
\end{table}

The Woods-Saxon potentials have a common spatial dependence, so $H_{\rm new}$ vanishes.
As a further step, we use self-consistent RMF potentials to test the expansion for different scalar and vector profiles, for which $\boldsymbol{\nabla} V\times\boldsymbol{\nabla} S$ need not vanish.
For this purpose, the self-consistent RMF calculation with the effective interaction NL3 \cite{Lalazissis1997Phys.Rev.C55.540--543} is performed for $^{154}$Sm in the axially symmetric HO basis \cite{Gambhir1990Ann.Phys.198.132}, with $N_F=12$ and a basis deformation of $0.3$.
The pairing correlation is treated in the constant-gap BCS approximation with $\Delta_n=\Delta_p=12/\sqrt A$~MeV over the bound levels.
The meson and Coulomb fields are expanded in even multipoles through $l=12$ on a radial grid extending to 20~fm with a density-mesh spacing of $0.1$~fm.
For protons, the vector potential includes the direct Coulomb field generated by the proton density.
This field and its derivatives are included in both the Dirac and reconstituted FW calculations.
The binding energy $1266.2$~MeV and the charge radius $5.117$~fm are close to the experimental values $1266.9$~MeV \cite{Wang2021Chin.Phys.C45.030003} and $5.105$~fm \cite{Angeli2013At.DataNucl.DataTables99.69}, and the deformation is $\beta_2=0.32$.
We then freeze the resulting scalar and vector potentials and use them in both the Dirac and reconstituted FW calculations. Both calculations use a deformed HO basis with deformation $0.322$ and the larger $N_F$ values specified above.
For the density comparison, the lowest $N/2$ exact neutron levels and their reconstituted FW counterparts are fully occupied, including the time-reversed states, as for the Woods-Saxon test.
Thus, the frozen-field density benchmark uses the same sharp occupied configuration in the two pictures, rather than the BCS occupations used to generate the fields.
Compared with the Woods-Saxon potential, the self-consistent potentials are deeper, e.g., $S=-422$~MeV at the center for neutrons, so that $M^\ast$ is smaller.
Moreover, since the $\sigma$ and $\omega$ fields have different shapes, $\boldsymbol{\nabla} V\times\boldsymbol{\nabla} S\neq0$, and the term $H_{\rm new}$ does not vanish.

The results are summarized in Table~\ref{tab:rmf}.
At third order, the rms deviations for the NL3 potentials are $200$~keV for neutrons and $187$~keV for protons.
The neutron rms deviation is about $23\%$ larger than the Woods-Saxon value of $162$~keV, consistent with the smaller $M^\ast$ in the NL3 fields.
The largest discrepancies, about $-0.4$~MeV, are found for the high-$j$ orbitals near the Fermi surfaces, i.e., the members of the neutron $1i_{13/2}$ and proton $1h_{11/2}$ orbitals.
For the densities, the uncorrected differences are larger than for the Woods-Saxon potential.
For $N_F=24$, the density-operator corrections reduce the rms discrepancies in the scalar and vector densities to about $9\%$ and $52\%$ of their uncorrected values, respectively.
The remaining vector-density discrepancy is concentrated at the surface along the symmetry axis.
Its maximum is $0.96$, $1.13$, and $1.20\times10^{-3}$~fm$^{-3}$ for $N_F=20$, 24, and 28, respectively, while the moments change much less with the basis size.
For $N_F=24$, the compact density convention differs locally from strict third-order re-expansion by at most $0.153\times10^{-3}$~fm$^{-3}$ for $\rho_v$ and $0.219\times10^{-3}$~fm$^{-3}$ for $\rho_s$.

Finally, let us discuss the size of the new term $H_{\rm new}$.
Its largest matrix element between bound states is only $0.30$~keV for neutrons and $0.11$~keV for protons, to be compared with the off-diagonal matrix elements of $\mathcal{H}_{\rm rFW,3}$ of several hundred keV.
In order to see the dependence on the misalignment, Eq.~(\ref{eq:HmissSD}), we have also used Woods-Saxon potentials with different deformations for $\Sigma$ and $\Delta$.
Even for a difference of $0.2$ between the two deformations, the matrix elements are at most $2.2$~keV, and omitting $H_{\rm new}$ changes the wave functions by $1-|\langle\varphi|\varphi'\rangle|\sim10^{-7}$ and the densities by at most $2.4\times10^{-5}$~fm$^{-3}$.
This is because the central potential $\Sigma$ is shallow, so that $|\boldsymbol{\nabla}\Sigma|$ is about an order of magnitude smaller than $|\boldsymbol{\nabla}\Delta|$, and the two gradients are nearly parallel in the surface region.
Therefore, the term $H_{\rm new}$ is necessary for the Hermiticity of the Hamiltonian in deformed systems, while its numerical effects are small for the potentials examined here.

\section{Summary and Perspectives}\label{sec:V}

We have extended the reconstituted FW transformation to axially deformed systems.
The Hermitian Hamiltonian and the vector- and scalar-density operators are derived through the $1/{M^\ast}^3$ order.
The term $H_{\rm new} \propto i\boldsymbol{\Sigma}\cdot(\boldsymbol{\nabla} V\times\boldsymbol{\nabla} S)$ is required for Hermiticity when the potential gradients are not collinear.
It vanishes in the spherical limit, where the formalism reduces to that of Ref.~\cite{Guo2020Phys.Rev.C101.024304}.

For the Woods-Saxon potentials, the rms deviations of the third-order energies are $0.15$--$0.18$~MeV over $-0.3\le\beta_2\le0.5$, with no systematic increase with deformation.
The comparison with conventional SRG in the same HO basis confirms the much faster convergence of the expansion in powers of $1/M^\ast$.
The largest energy error, $0.37$~MeV, occurs in a high-$j$ branch with a comparable error in the spherical limit.
The splittings of the four pseudospin doublets shown agree with the exact Dirac values within $0.24$~MeV.
The subspace calculation in Appendix~\ref{app:crossing} illustrates the local limitation of nondegenerate perturbation theory near an avoided crossing.

With the first-order-corrected wave functions, the density-operator corrections reduce the scalar-density discrepancies by about an order of magnitude and also improve the vector densities.
The vector quadrupole corrections are small in the cases examined.
Their Darwin contribution vanishes, while the spin-current and potential-gradient contributions remain finite.
The frozen self-consistent NL3 potentials yield similar improvements in the neutron densities. The rms deviations of the single-particle energies are $200$~keV for neutrons and $187$~keV for protons. The proton calculations include the Coulomb field.
The nonzero $H_{\rm new}$ matrix elements for bound states are in general less than $0.3$~keV in these fields.
This is a frozen-field benchmark, without self-consistent feedback from the transformed densities.

Future work includes deriving the $1/{M^\ast}^4$-order terms to improve high-$l$ energies and implementing self-consistent calculations with the transformed operators.
The Hamiltonian~(\ref{eq:H3D}) and densities~(\ref{eq:rhov}) and (\ref{eq:rhos}) do not assume axial symmetry and can also be applied to triaxial systems.

\begin{acknowledgments}
The authors thank Youngman Kim for useful discussions.
Y.G. is supported by RIKEN Special Postdoctoral Researchers Program.
H.L. acknowledges the JSPS Grant-in-Aid for Scientific Research under Grants No.~JP26K07063 and No.~JP26K01431.
\end{acknowledgments}

\appendix
\section{Operator derivation and comparison with previous formulations}\label{app:A}

\subsection{Second-order term of the Baker-Campbell-Hausdorff expansion}\label{app:BCH}

In this appendix, Eq.~(\ref{eq:BCH2}) is derived.
With $X\equiv\frac{1}{M^\ast}\tilde{O}+\tilde{O}\frac{1}{M^\ast}$, one has $\tilde{\Lambda}=-\frac{i\beta}{4}X$.
Since $1/M^\ast$ and $\tilde{\varepsilon}$ commute with $\beta$ and with each other, and $\beta Y\beta=-Y$ for the odd operators $Y$, one has
\begin{align}
[\tilde{\Lambda},\tilde{\varepsilon}]&=-\frac{i}{4}\beta[X,\tilde{\varepsilon}]=-\frac{i}{2M^\ast}\beta\,\mathcal{C},\\
[\tilde{\Lambda},[\tilde{\Lambda},\tilde{\varepsilon}]]&=-\frac{1}{8}\Big[\beta X,\frac{\beta}{M^\ast}\mathcal{C}\Big]=\frac{1}{8}\Big[X,\frac{1}{M^\ast}\mathcal{C}\Big],
\end{align}
with $\mathcal{C}\equiv[\tilde{O},\tilde{\varepsilon}]$, where $[1/M^\ast,\mathcal{C}]=0$ has been used.
Using $\tilde{O}\frac{1}{M^\ast}=\frac{1}{M^\ast}\tilde{O}+\mathcal{B}$, the two parts of $X$ give
\begin{align}
\Big[\frac{1}{M^\ast}\tilde{O},\frac{1}{M^\ast}\mathcal{C}\Big]&=\frac{1}{{M^\ast}^2}[\tilde{O},\mathcal{C}]+\frac{1}{M^\ast}\mathcal{B}\mathcal{C},\\
\Big[\tilde{O}\frac{1}{M^\ast},\frac{1}{M^\ast}\mathcal{C}\Big]&=\frac{1}{{M^\ast}^2}[\tilde{O},\mathcal{C}]+\frac{2}{M^\ast}\mathcal{B}\mathcal{C}-\frac{1}{M^\ast}\mathcal{C}\mathcal{B},
\end{align}
and therefore
\begin{align}
-\frac{1}{2}[\tilde{\Lambda},[\tilde{\Lambda},\tilde{\varepsilon}]]
=\,&-\frac{1}{8{M^\ast}^2}[\tilde{O},\mathcal{C}]-\frac{3}{16M^\ast}\mathcal{B}\mathcal{C}+\frac{1}{16M^\ast}\mathcal{C}\mathcal{B}\nonumber\\
=\,&-\frac{1}{8{M^\ast}^2}[\tilde{O},\mathcal{C}]-\frac{1}{8M^\ast}\mathcal{B}\mathcal{C}+\frac{1}{16M^\ast}[\mathcal{C},\mathcal{B}],
\end{align}
which is Eq.~(\ref{eq:BCH2}).
For $\mathcal{B}=\boldsymbol{\alpha}\cdot\bm{b}$ and $\mathcal{C}=\boldsymbol{\alpha}\cdot\bm{c}$ with $c$-number vectors $\bm{b}=i\boldsymbol{\nabla} S/{M^\ast}^2$ and $\bm{c}=-i\boldsymbol{\nabla} V$, the identity $[\boldsymbol{\alpha}\cdot\bm{c},\boldsymbol{\alpha}\cdot\bm{b}]=2i\boldsymbol{\Sigma}\cdot(\bm{c}\times\bm{b})$ gives Eq.~(\ref{eq:Hmiss}).
These identities, as well as Eqs.~(\ref{eq:H3D})--(\ref{eq:rhos}) and their spherical limits, have been verified symbolically.

\subsection{Spherical limit and relation to the SRG formulation}\label{app:comparison}

For spherical potentials $S(r)$ and $V(r)$, the term $H_{\rm new}$ vanishes, and Eqs.~(\ref{eq:H3D}) reduce exactly to the radial Hamiltonian of Ref.~\cite{Guo2020Phys.Rev.C101.024304}, i.e., Eqs.~(14) there: $\mathcal{H}_{\rm rFW,0}$ and $\mathcal{H}_{\rm rFW,3}$ coincide with Eqs.~(14a) and (14d), and $\mathcal{H}_{\rm rFW,1}+\mathcal{H}_{\rm rFW,2}$ with Eqs.~(14b) and (14c).
The only difference is that the term $(1/2M^\ast)'/r=-S'/(2{M^\ast}^2r)$ in the radial form of $\mathbf{p}\cdot\frac{1}{2M^\ast}\mathbf{p}$, which is of the $1/{M^\ast}^2$ order, was counted in $\mathcal{H}_{\rm rFW,2}$ there.
Therefore, the spherical results of Ref.~\cite{Guo2020Phys.Rev.C101.024304} at the $1/{M^\ast}^2$ and $1/{M^\ast}^3$ orders are reproduced exactly by the present formalism.

The kinetic and spin-orbit structures in Eqs.~(\ref{eq:H3D}) can be compared with those in the operator $H_P$ of the conventional SRG method for deformed systems \cite{Guo2014Phys.Rev.Lett.112.062502}.
Expanding $1/M^\ast=1/M-S/M^2+S^2/M^3-\cdots$ in $\mathcal{H}_{\rm rFW,1}-p^2/2M$ reproduces the dynamical term $H_d$ through the $1/M^3$ order, while the effective-mass kinetic term retains higher powers of $S/M$.
For $\boldsymbol{\nabla} S\times\boldsymbol{\nabla}\Delta=0$, as for the common-shape potentials used in Ref.~\cite{Guo2014Phys.Rev.Lett.112.062502}, expanding the anticommutator in Eq.~(\ref{eq:H2}) similarly gives $H_c=\frac{1}{4M^2}(1-\frac{2S}{M})\boldsymbol{\sigma}\cdot(\boldsymbol{\nabla}\Delta\times\mathbf{p})$ through the $1/M^3$ order.

These correspondences concern the kinetic and spin-orbit structures and do not imply a term-by-term identity of the complete Hamiltonians.
In the conventional $1/M$ expansion, the FW and SRG Hamiltonians begin to differ at the $1/M^3$ order and are related by an additional block-diagonal unitary transformation \cite{Guo2019Chin.Phys.C43.114105}.
This transformation preserves the spectrum when the expansion is treated consistently, but redistributes the contributions of individual operators.
Matrix elements of other observables are equivalent when their operators and the states are transformed consistently as well.
The finite-order $1/M^\ast$ and $1/M$ calculations compared in Sec.~\ref{sec:IVB} retain different sets of higher-order terms, so their numerical spectra need not coincide.

\section{A near-degeneracy check}\label{app:crossing}

To test the energy approximation near a small gap, we consider a pair of $\Omega^\pi=1/2^+$ states at $\beta_2=0.470$ calculated with $N_F=24$.
Here $h_{jk}=\langle\varphi_j^{(2)}|\mathcal H_{\rm rFW,3}|\varphi_k^{(2)}\rangle$ denotes the matrix element of the third-order term between $\mathcal H^{(2)}$ eigenstates.
The $\mathcal H^{(2)}$ gap of this pair is $84.13$~keV and $|h_{12}|=64.50$~keV, giving a mixing ratio $|h_{12}|/|\varepsilon_1^{(2)}-\varepsilon_2^{(2)}|=0.77$.
The exact energies of the pair are $-6.41724$ and $-6.10642$~MeV.
Let $Q_m$ be the orthogonal projector onto $m$ eigenstates of $\mathcal H^{(2)}$ with the same $\Omega^\pi$.
Table~\ref{tab:crossing} compares nondegenerate first-order energies with the eigenvalues in this space of
\begin{equation}\label{eq:Heff}
H_{\rm eff}^{(m)}=Q_m\big(\mathcal H^{(2)}+\mathcal H_{\rm rFW,3}\big)Q_m.
\end{equation}
Starting from the identified pair, we add neighboring $\mathcal H^{(2)}$ eigenstates to form four- and six-state spaces.
The resulting eigenstates are matched to the Dirac pair by their wave-function overlaps.

\begin{table}[t]
\caption{Energy errors $\varepsilon^{\rm approx}-\varepsilon^{\rm Dirac}$ for the $\Omega^\pi=1/2^+$ pair at $\beta_2=0.470$. The two columns refer to the lower and upper exact Dirac levels, respectively.
All energy errors are given in keV.}\label{tab:crossing}
\begin{ruledtabular}
\begin{tabular}{lrr}
Treatment & Lower level & Upper level\\
\hline
Nondegenerate first order & $+76.2$ & $-16.7$\\
Two-state $H_{\rm eff}$ & $+58.6$ & $+1.0$\\
Four-state $H_{\rm eff}$ & $+58.4$ & $-0.4$\\
Six-state $H_{\rm eff}$ & $+55.5$ & $-4.4$\\
\end{tabular}
\end{ruledtabular}
\end{table}

The subspace calculations reduce both energy errors relative to nondegenerate first-order perturbation theory.
Enlarging the space from two to six states changes each energy by less than $6$~keV.
These calculations retain repeated couplings within the selected subspaces without adding the missing higher-order Hamiltonian terms.
They serve as local checks, while all spectral benchmarks in the main text retain the nondegenerate first-order prescription.

For the occupied neutron states in the density tests, $\delta\varphi_k$ denotes the first-order correction in Eq.~(\ref{eq:wfPT}), before multiplication by $\mathcal N_k$.
Its largest norm $\|\delta\varphi_k\|$ is $0.079$ for WS at $\beta_2=0.3$ and $0.084$ for the frozen NL3 neutron potential, both with $N_F=24$.


%

\end{document}